\documentclass[11pt]{article}
\usepackage{lmodern}
\usepackage{lmodern}
\usepackage[T1]{fontenc}
\usepackage[utf8]{inputenc}
\usepackage[a4paper]{geometry}
\usepackage{color}
\usepackage{array}
\usepackage{booktabs}
\usepackage{amsmath}
\usepackage{amssymb}
\usepackage[numbers,sort&compress]{natbib}
\usepackage[unicode=true,
 bookmarks=false,
 breaklinks=false,pdfborder={0 0 1},backref=section,colorlinks=true]
 {hyperref}
\hypersetup{
 linkcolor=blue,citecolor=blue,urlcolor=blue}

\makeatletter

\providecommand{\tabularnewline}{\\}

\@ifundefined{date}{}{\date{}}
\usepackage{color}
\usepackage{array}

\title{Remnant frames and non-unique dark energy in $f(Q)$ cosmology}
\author{Abdelghani Berrabah\\[4pt]
{\small Theoretical Physics Laboratory, Faculty of Physics, University of Bab-Ezzouar,}\\
{\small USTHB, Boite Postale 32, El Alia, Algiers 16111, Algeria}\\
{\small \href{mailto:abdelghani.berrabah@usthb.edu.dz}{abdelghani.berrabah@usthb.edu.dz}}}

\makeatother

\begin{document}
\maketitle 
\begin{abstract}
In this paper, we ask which connections yield exact FLRW metric field
equations in $f(Q)$ gravity without imposing homogeneity and isotropy
on the connection itself. The covariant metric equations depend on
the connection only through the non-metricity scalar $Q$ and the
term $P_{\mu\nu}^{\lambda}\partial_{\lambda}Q$. We show that, for
homogeneous and isotropic metrics, $Q$ must depend only on time and
the component $P^{t}{}_{\mu\nu}$ must take the FLRW form whenever
$f_{QQ}\dot{Q}\neq0$. Assuming that the functions $\xi^{\alpha}$
generating the connection are affine in the spatial coordinates, the
connections correspond to moving frames $\xi=(T(t),S(t)x+v(t))$.
The connection equation classifies them into three categories. For
$\operatorname{tr}M=\operatorname{tr}M^{2}=0$, where $M=S^{-1}\dot{S}$,
the background equations coincide with those of the coincident gauge
for any choice of $f$. The remaining volume-preserving frames require
a constant $Q$, so every $f(Q)$ reduces to general relativity with
an effective cosmological constant. Volume-changing frames involve
one arbitrary function of time, so specifying $f(Q)$ alone does not
fix the dark energy behaviour. 
\end{abstract}
\medskip{}

\section{Introduction}

\noindent \label{sec:intro}

The late-time accelerated expansion of the universe was observed in
type Ia supernovae \citep{riess1998,perlmutter1999} and later confirmed
by the cosmic microwave background and baryon acoustic oscillations
\citep{planck2018,desi2025}. A cosmological constant fits the data
well, but its observed value is difficult to explain \citep{weinberg1989}.
This has motivated both dynamical dark energy \citep{copeland2006}
and modified gravity \citep{clifton2012}. Among these theories, teleparallel
formulations have been widely studied \citep{bj2019trinity,krssak2019,bahamonde2023}.

In symmetric teleparallel gravity, spacetime has a flat, torsion-free
connection, so gravity is described entirely by the non-metricity
tensor $Q_{\alpha\mu\nu}=\nabla_{\alpha}g_{\mu\nu}$ \citep{nester1999,bj2018cgr,bj2018palatini,koivisto2018}.
The simplest model is the Symmetric Teleparallel Equivalent of General
Relativity (STEGR). Its action differs from the Einstein--Hilbert
action by a boundary term and gives the same field equations as General
Relativity \citep{bj2018cgr,bj2019trinity}. Its nonlinear extension,
$f(Q)$ gravity, adds terms to the Friedmann equation that generically
mimic a dark-energy fluid, which has made it a common model of late-time
acceleration \citep{bj2020cosmo,heisenberg2024review}. Many forms
of $f$ have been proposed \citep{lazkoz2019,ayuso2021,frusciante2021,khyllep2021,anagnostopoulos2021,atayde2021,albuquerque2022,capozziello2022,lymperis2022,khyllep2023,paliathanasis2023dyn}.
These models have been tested with growth and redshift-space-distortion
data \citep{barros2020,atayde2021,anagnostopoulos2021}, and more
recently with DESI baryon acoustic oscillations \citep{paliathanasis2025desi}.

In this framework, the affine connection is an independent dynamical
field. Any flat, torsion-free connection can be parametrised by four
arbitrary functions $\xi^{\alpha}(x)$, and setting $\xi^{\alpha}=x^{\alpha}$
gives the coincident gauge, where the connection vanishes \citep{bj2018cgr,bj2022lost,blixt2024}.
Standard $f(Q)$ cosmology assumes that the connection shares the
six Killing symmetries of the spatially flat FLRW metric, which restricts
it to three branches \citep{hohmann2019sym,hohmann2021class,hohmann2021,dambrosio2022,heisenberg2023,zhao2022}.
Another family appears when spatial curvature is included \citep{dimakis2022,shabani2024,jensko2025}.
Of the three spatially flat branches, two modify the Friedmann equations
through their free function, and the third reproduces the coincident-gauge
equations for the same $f(Q)$. The choice of connection is therefore
physical \citep{dambrosio2022,dimakis2022,subramaniam2023,shabani2023,guzman2024,chakraborty2025,dutta2025,ayuso2025}
and it affects matter conservation \citep{deloo2023} , cosmological
perturbations \citep{hohmann2021pert,heisenberg2024pert}. The same
freedom appears in anisotropic and minisuperspace models \citep{dimakis2021,esposito2022,dimakis2023,paliathanasis2023,paliathanasis2024,murtaza2025}.

It is therefore unclear whether the background cosmology is fixed
once $f(Q)$ is chosen, or whether it depends on the choice of connection.
Imposing a homogeneous and isotropic connection reduces this ambiguity,
but that assumption is stronger than cosmology requires. Background
observations constrain only the metric field equations, which determine
the expansion history. Here we ask which connections yield exact FLRW
metric field equations without requiring the connection itself to
be homogeneous or isotropic, and we examine the resulting dark-energy
phenomenology. Any connection that violates these symmetries without
altering the background dynamics remains invisible by background probes.
Even so, it may still matter physically, because strong coupling,
ghosts, and the number of propagating degrees of freedom in $f(Q)$
all depend on the background connection \citep{hu2022,dambrosio2023ham,tomonari2024,gomes2024}.

A similar question has been studied in teleparallel gravity with torsion.
Nonlinear $f(T)$ theories \citep{bengochea2009,linder2010,cai2016}
are not locally Lorentz invariant in their original pure-tetrad form
\citep{li2011a,sotiriou2011}. In the covariant formulation, the same
issue reappears in the choice of spin connection \citep{krssak2016,krssak2019}.
The local Lorentz transformations that leave the field equations unchanged
around a given solution form the ``remnant group'', which has been
investigated for FLRW and Bianchi I spacetimes \citep{ferraro2015}.
It is related to the non-unique time evolution found earlier \citep{ong2013},
as discussed in \citet{chen2015}. The ``good tetrads'' \citep{tamanini2012}
answer the $f(T)$ version of our question, and the covariant formulation
of $f(Q)$ \citep{zhao2022} raises the same question in symmetric
teleparallel gravity.

In the present work, we construct connections that are not necessarily
invariant under the isometries of the metric, so the Lie derivative
of the connection along the FLRW Killing vectors need not to vanish.
We begin with the covariant form of the field equations \citep{zhao2022,heisenberg2024review},
in which the metric equations involve the connection only through
$Q$ and $P^{\lambda}{}_{\mu\nu}\partial_{\lambda}Q$. For $Q=Q(t)$,
only $P^{t}{}_{\mu\nu}$ enters, and the field equations take the
FLRW form. We show that connections with linear affine fields are
the coincident gauge seen from moving frames. These extend the constant
affine freedom of the coincident gauge \citep{bj2022lost} to time-dependent
frames, and give FLRW-form equations that depend on two functions
of time. The connection equation sorts these frames into three different
classes. 

The paper is organised as follows. In Section \ref{sec:fQ}, we review
the basic elements of $f(Q)$ gravity and its connection. In Section
\ref{sec:condition}, we derive the two conditions under which a connection
yields FLRW-form metric equations. Section \ref{sec:frames} introduces
the affine linear connections, which reduce to moving frames, and
Section \ref{sec:invisible} classifies them using the connection
equation and relates them to the three symmetric branches. Section
\ref{sec:darkenergy} discusses the consequences for dark energy,
and Section \ref{sec:conclusions} presents our conclusions.

\section{\texorpdfstring{$f(Q)$}{f(Q)} gravity and its connection}

\label{sec:fQ}

In this section, we review the basic elements of $f(Q)$ gravity.
We begin with the non-metricity tensor and its two traces, 
\begin{equation}
Q_{\alpha\mu\nu}=\nabla_{\alpha}g_{\mu\nu},\qquad Q_{\alpha}=Q_{\alpha}{}^{\mu}{}_{\mu},\qquad\tilde{Q}_{\alpha}=Q^{\mu}{}_{\mu\alpha}.
\end{equation}
From the disformation $L^{\alpha}{}_{\mu\nu}=\tfrac{1}{2}Q^{\alpha}{}_{\mu\nu}-Q_{(\mu}{}^{\alpha}{}_{\nu)}$,
we define the non-metricity conjugate 
\begin{equation}
P^{\alpha}{}_{\mu\nu}=-\tfrac{1}{2}L^{\alpha}{}_{\mu\nu}+\tfrac{1}{4}\left(Q^{\alpha}-\tilde{Q}^{\alpha}\right)g_{\mu\nu}-\tfrac{1}{4}\,\delta_{(\mu}^{\alpha}Q_{\nu)},\label{eq:P}
\end{equation}
and the non-metricity scalar $Q=Q_{\alpha\mu\nu}P^{\alpha\mu\nu}$.
With this sign convention, the coincident gauge on flat FLRW gives
$Q=-6H^{2}$.

The theory is defined by the action $S=\tfrac{1}{2}\int d^{4}x\sqrt{-g}\,f(Q)+S_{m}$,
with $8\pi G=1$, where the matter action $S_{m}$ depends only on
the metric. In this convention, $\mathring{R}=Q$ up to a total derivative.

Varying the action with respect to the metric gives the covariant
metric field equations \citep{lin2021,zhao2022,heisenberg2024review},
\begin{equation}
E_{\mu\nu}\equiv f_{Q}\,\mathring{G}_{\mu\nu}+\tfrac{1}{2}\,g_{\mu\nu}\left(f_{Q}Q-f\right)+2f_{QQ}\,P^{\lambda}{}_{\mu\nu}\,\partial_{\lambda}Q=T_{\mu\nu}.\label{eq:metric}
\end{equation}
Here $\mathring{G}_{\mu\nu}$ is the Einstein tensor of the Levi-Civita
connection, and $f_{Q}$, $f_{QQ}$ are derivatives of $f$. Variation
with respect to the connection gives the connection equation, 
\begin{equation}
C_{\alpha}\equiv\nabla_{\mu}\nabla_{\nu}\left(\sqrt{-g}\,f_{Q}\,P^{\mu\nu}{}_{\alpha}\right)=0,\qquad P^{\mu\nu}{}_{\alpha}=g^{\nu\beta}P^{\mu}{}_{\beta\alpha}.\label{eq:connection}
\end{equation}
Because $S_{m}$ does not depend on $\Gamma$, the generalised Bianchi
identity makes this equation a consequence of the metric equations
and matter conservation \citep{heisenberg2024review}. 

Any flat, torsion-free connection \citep{bj2018cgr} can be written
in terms of four arbitrary functions $\xi^{\alpha}(x)$, which we
call the affine fields, as 
\begin{equation}
\Gamma^{\alpha}{}_{\mu\nu}=\frac{\partial x^{\alpha}}{\partial\xi^{\lambda}}\,\partial_{\mu}\partial_{\nu}\xi^{\lambda}.\label{eq:stueckelberg}
\end{equation}
The coincident gauge corresponds to $\xi^{\alpha}=x^{\alpha}$. Two
choices of $\xi$ that differ by a constant linear map, $\xi\to\Lambda\xi+c$,
give the same connection \citep{bj2022lost}, and we count connections
only up to such maps.

\section{Connection and FLRW equations}

\label{sec:condition}

In the metric equation \eqref{eq:metric}, the tensors $\mathring{G}_{\mu\nu}$
and $g_{\mu\nu}$ are already homogeneous and isotropic. The connection
enters only through the scalar $Q$, inside $f$, $f_{Q}$ and $f_{QQ}$,
and through the combination $P^{\lambda}{}_{\mu\nu}\partial_{\lambda}Q$.

The first condition is that $Q$ is homogeneous, 
\begin{equation}
Q=Q(t).\label{eq:cond1}
\end{equation}
The last term of \eqref{eq:metric} then becomes $2f_{QQ}\dot{Q}\,P^{t}{}_{\mu\nu}$. 

For $f_{QQ}\dot{Q}\neq0$, the second condition is that this component
takes the FLRW form, 
\begin{equation}
P^{t}{}_{tt}=A(t),\qquad P^{t}{}_{ti}=0,\qquad P^{t}{}_{ij}=B(t)\,a^{2}\delta_{ij}.\label{eq:cond2}
\end{equation}
The three spatial components $P^{i}{}_{\mu\nu}$ do not appear in
the background equations, because $\partial_{i}Q=0$. But they do
enter the perturbation equations through the term $2f_{QQ}P^{i}{}_{\mu\nu}\,\partial_{i}\delta Q$.

When both conditions are satisfied, the effective energy density and
pressure are 
\begin{align}
\rho & =3H^{2}f_{Q}-\tfrac{1}{2}\left(f_{Q}Q-f\right)+2f_{QQ}\,\dot{Q}\,A,\label{eq:rho}\\
p & =-\left(2\dot{H}+3H^{2}\right)f_{Q}+\tfrac{1}{2}\left(f_{Q}Q-f\right)+2f_{QQ}\,\dot{Q}\,B.\label{eq:p}
\end{align}
All information about the connection entering the background is contained
in the three functions of time $Q(t)$, $A(t)$ and $B(t)$.

For the connection equation \eqref{eq:connection}, the Bianchi identity
of Section \ref{sec:fQ} gives $C_{\nu}\propto\sqrt{-g}\,\mathring{\nabla}^{\mu}E_{\mu\nu}$.
When $E_{\mu\nu}$ has the FLRW form, the spatial part of this divergence
vanishes identically. Hence $C_{i}\equiv0$, and $C_{t}=0$ is equivalent
to $\dot{\rho}+3H(\rho+p)=0$ for the effective fluid \eqref{eq:rho}
and \eqref{eq:p}. 

\section{The moving frames}

\label{sec:frames}

Having reduced the problem to two conditions, we now look explicitly
for connections that satisfy them. The construction relies on the
fact that the symmetric teleparallel connection is purely inertial
\citep{bj2019trinity,bj2018palatini}. 

We consider affine fields that depend on time and are affine in the
spatial coordinates, 
\begin{equation}
\xi^{t}=T(t)+\Omega_{j}(t)\,x^{j},\qquad\xi^{i}=S^{i}{}_{j}(t)\,x^{j}+v^{i}(t),\qquad\det(\partial\xi^{\mu}/\partial x^{\nu})\neq0.\label{eq:linearclass}
\end{equation}
For $f_{QQ}\dot{Q}\neq0$, this class reduces, up to constant linear
maps,\footnote{See Appendix~\ref{app:frames-1}.} to 
\begin{equation}
\xi^{t}=T(t),\qquad\xi^{i}=S^{i}{}_{j}(t)\,x^{j}+v^{i}(t),\qquad\dot{T}\neq0,\ \det S\neq0.\label{eq:frames}
\end{equation}
The non-zero components of the connection are 
\begin{equation}
\begin{gathered}\Gamma^{t}{}_{tt}=k\equiv\ddot{T}/\dot{T},\qquad\Gamma^{i}{}_{tj}=\Gamma^{i}{}_{jt}=M^{i}{}_{j},\\
\Gamma^{i}{}_{tt}=\Big[S^{-1}\big(\ddot{S}x+\ddot{v}\big)-k\,S^{-1}\big(\dot{S}x+\dot{v}\big)\Big]^{i},
\end{gathered}
\label{eq:framegamma}
\end{equation}
where $M\equiv S^{-1}\dot{S}$. This connection is flat and torsion-free
by construction. Using $S^{-1}\ddot{S}=\dot{M}+M^{2}$, the last component
$\Gamma^{i}{}_{tt}$ grows linearly with $x$.

A direct calculation, given in Appendix~\ref{app:frames}, yields
\begin{equation}
Q=-6H^{2}+3H\,\lambda+\nu,\qquad A=\tfrac{1}{4}\,\lambda,\qquad B=\tfrac{1}{4}\,\lambda-H,\label{eq:frameQAB}
\end{equation}
which depends on only two combinations of the frame motion, 
\begin{equation}
\lambda\equiv\operatorname{tr}M,\qquad\nu\equiv k\,\lambda-\operatorname{tr}\left(M^{2}\right).
\end{equation}

\section{Classification from the background equations}

\label{sec:invisible}

As shown in the previous sections, the background equations depend
on a connection only through three functions of time: $Q$, $A$ and
$B$. It is convenient to measure their deviations from the coincident-gauge
values, 
\begin{equation}
\Delta Q\equiv Q+6H^{2},\qquad A,\qquad\beta\equiv B+H.\label{eq:deviations}
\end{equation}

We impose the connection equation as a condition on these functions,
which is equivalent to $\dot{\rho}+3H(\rho+p)=0$, for the effective
fluid \eqref{eq:rho}--\eqref{eq:p}. In terms of \eqref{eq:deviations}
and $J\equiv f_{QQ}\dot{Q}$, it reads\footnote{See Appendix~\ref{app:connection-equation} for details.}
for any connection satisfying the two conditions 
\begin{equation}
2\,\frac{d}{dt}\left(a^{3}J\,A\right)=a^{3}J\left(\tfrac{1}{2}\,\Delta Q-6H\beta\right).\label{eq:onshellgen}
\end{equation}
For the moving frames, $A=\beta=\tfrac{1}{4}\lambda$ and $\Delta Q=3H\lambda+\nu$,
so Eq.~\eqref{eq:onshellgen} reduces to 
\begin{equation}
\frac{d}{dt}\left(a^{3}J\,\lambda\right)=a^{3}J\,\nu.\label{eq:onshell}
\end{equation}
Since $A=\beta$ for moving frames, Eq.~\eqref{eq:onshell} divides
them into exactly three cases, summarised in Table~\ref{tab:onshell}.

\begin{table}[h]
\centering \caption{Classification of moving frames at the background level for $f_{QQ}\protect\neq0$.}
\label{tab:onshell} 
\global\long\def\arraystretch{1.3}%
\begin{tabular}{@{}>{\raggedright}p{2.8cm}>{\raggedright}p{3cm}>{\raggedright}p{3.2cm}>{\raggedright\arraybackslash}p{3.4cm}@{}}
\toprule 
Case  & Condition  & Moving frames  & Consequence\tabularnewline
\midrule 
Invisible  & $\Delta Q=A=\beta=0$  & $\operatorname{tr}M=\operatorname{tr}M^{2}=0$  & coincident-gauge equations, for every $f$\tabularnewline
\midrule 
Same $P^{t}$, different $Q$  & $A=\beta=0$, $\Delta Q\neq0$  & $\operatorname{tr}M=0$, $\operatorname{tr}M^{2}\neq0$  & only constant $Q$: GR with $\Lambda_{{\rm eff}}$\tabularnewline
\midrule 
Volume-changing  & $A\neq0$  & $\operatorname{tr}M\neq0$  & one ODE; for $J\neq0$, $\lambda(t)$ stays free\tabularnewline
\bottomrule
\end{tabular}
\end{table}

\subsection{Case 1: invisible connections}

If we set 
\begin{equation}
\Delta Q=A=\beta=0,\label{eq:invisible}
\end{equation}
then Eq.~\eqref{eq:onshellgen} is satisfied identically, and the
metric equations coincide with those of the coincident gauge for every
$f(Q)$. For moving frames this condition corresponds to $\operatorname{tr}M=\operatorname{tr}M^{2}=0$,
while $T(t)$ and $v(t)$ remain arbitrary. We refer to these as remnant
frames, since the background equations cannot distinguish such a connection
from the coincident gauge.

\subsection{\texorpdfstring{Case 2: same $P^{t}$, different $Q$}{Case 2:
same Pt, different Q}}

If $A=\beta=0$ but $\Delta Q\neq0$, Eq.~\eqref{eq:onshellgen}
reduces to $J\,\Delta Q=0$, so that $J=0$ and, for $f_{QQ}\neq0$,
$Q=Q_{0}$ is constant. Provided $f_{Q}(Q_{0})\neq0$, the metric
equations then reduce to those of General Relativity, 
\begin{equation}
\mathring{G}_{\mu\nu}+\Lambda_{{\rm eff}}\,g_{\mu\nu}=\frac{T_{\mu\nu}}{f_{Q}(Q_{0})},\qquad\Lambda_{{\rm eff}}=\frac{f_{Q}(Q_{0})\,Q_{0}-f(Q_{0})}{2f_{Q}(Q_{0})}.\label{eq:lambdaeff}
\end{equation}
Here the effective cosmological constant is determined by the connection
through $Q_{0}$. Constant $Q$ solutions are already known for symmetric
connections \citep{dimakis2022,dambrosio2022,guzman2024,ayuso2025};
in the present construction they arise for connections that break
symmetry. 

\subsection{Case 3: volume-changing connections}

If $A\neq0$, Eq.~\eqref{eq:onshellgen} provides one equation relating
the functions that describe the connection, which for the moving frames
are $\lambda$ and $\nu$. With $\nu=\Delta Q-3H\lambda$ and $J=f_{QQ}\dot{Q}$,
Eq.~\eqref{eq:onshell} reads 
\begin{equation}
\lambda\,\dot{J}=J\left(Q+6H^{2}-6H\lambda-\dot{\lambda}\right).\label{eq:case3ode}
\end{equation}
 The background contains three unknown functions, $H$, $Q$ and $\lambda$
(since $\nu$ is fixed by $Q$), but only two independent metric equations,
\eqref{eq:rho} and \eqref{eq:p}. The connection equation adds no
new constraint because it follows from the metric equations and matter
conservation. 

The free function enters the Friedmann equation \eqref{eq:rho} through
the term $2JA=J\lambda/2$. As long as $J\neq0$, the expansion history
depends on this function, and the same initial data can lead to different
background scenarios. 

\subsection{Relation to the symmetric branches}

\label{par:branches}

We now show how the connections that share all the symmetries of a
flat FLRW universe \citep{hohmann2021,dambrosio2022,heisenberg2024review}
are classified in Table \ref{tab:branches}: 
\begin{itemize}
\item Connection I, $\Gamma^{t}{}_{tt}=\gamma$, is the moving frame $\xi=(T(t),x)$
with $\gamma=\ddot{T}/\dot{T}$; it has $\lambda=\nu=0$ and is invisible. 
\item Connection II, $\Gamma^{t}{}_{tt}=\gamma+\dot{\gamma}/\gamma$ and
$\Gamma^{i}{}_{tj}=\gamma\,\delta^{i}{}_{j}$, is the moving frame
$\xi=(s(t),\,s(t)\,x)$ with $\gamma=\dot{s}/s$, for which $\lambda=3\gamma$
and $\nu=3\dot{\gamma}=\dot{\lambda}$, and Eq. \eqref{eq:frameQAB}
gives $Q=-6H^{2}+9H\gamma+3\dot{\gamma}$ in our sign convention.
Connection II is case~3 when $T=s$. 
\item Connection~III, $\Gamma^{t}{}_{tt}=-\dot{\gamma}/\gamma$ and $\Gamma^{t}{}_{ij}=\gamma\,\delta_{ij}$,
does not belong to the linear class of affine fields considered in
this work. 
\end{itemize}
\begin{table}[h]
\centering \caption{The three symmetric connections on flat FLRW.}
\label{tab:branches} %
\begin{tabular}{>{\raggedright}p{1.4cm}>{\raggedright}p{4cm}>{\raggedright}p{2.4cm}>{\raggedright\arraybackslash}p{3.9cm}}
\toprule 
Branch  & Affine fields $\xi^{\alpha}$  & $(\lambda,\nu)$  & Case\tabularnewline
\midrule 
I  & $(T(t),\,x)$, $\gamma=\ddot{T}/\dot{T}$  & $(0,\,0)$  & 1 $\Longrightarrow$ invisible\tabularnewline
\midrule 
II  & $(s(t),\,s(t)\,x)$, $\gamma=\dot{s}/s$  & $(3\gamma,\,3\dot{\gamma})$  & 3, with $\nu=\dot{\lambda}$ $\Longrightarrow$ no free function inside
the symmetric ansatz\tabularnewline
\midrule 
III  & not linear in $x$  & --  & outside the linear class\tabularnewline
\bottomrule
\end{tabular}
\end{table}

\section{Implications for dark energy}

\label{sec:darkenergy}

Writing the Friedmann equations in the standard form of General Relativity,
\begin{equation}
3H^{2}=\rho_{m}+\rho_{{\rm DE}},\qquad-\left(2\dot{H}+3H^{2}\right)=p_{m}+p_{{\rm DE}},
\end{equation}
and comparing with Eqs. \eqref{eq:rho}--\eqref{eq:p}, we find that
any connection satisfying the conditions of Section~\ref{sec:condition}
gives 
\begin{align}
\rho_{{\rm DE}} & =3H^{2}\left(1-f_{Q}\right)+\tfrac{1}{2}\left(f_{Q}Q-f\right)-2f_{QQ}\dot{Q}\,A,\label{eq:rhoDE}\\
p_{{\rm DE}} & =-\left(2\dot{H}+3H^{2}\right)\left(1-f_{Q}\right)-\tfrac{1}{2}\left(f_{Q}Q-f\right)-2f_{QQ}\dot{Q}\,B,\label{eq:pDE}
\end{align}
with equation of state parameter $w_{{\rm DE}}=p_{{\rm DE}}/\rho_{{\rm DE}}$.

\subsection{Coincident-gauge dark energy at the background level}

For the invisible frames, $\lambda=\nu=0$ and $Q=-6H^{2}$. For every
$f(Q)$, the quantities $\rho_{{\rm DE}}$, $p_{{\rm DE}}$ and $w_{{\rm DE}}$
are therefore identical to those of the coincident gauge. The background
results of coincident-gauge studies of $f(Q)$ dark energy \citep{lazkoz2019,anagnostopoulos2021,atayde2021}
thus apply without modification to this entire family of connections,
including anisotropic and inhomogeneous ones, and background observations
cannot distinguish between them. 

\subsection{A cosmological constant from the connection}

In Case~2, $J=0$ forces $Q$ to be constant (for $f_{QQ}\neq0$),
and the equations reduce to General Relativity with $G_{{\rm eff}}=G/f_{Q}(Q_{0})$
and the constant $\Lambda_{{\rm eff}}$ of Eq.~\eqref{eq:lambdaeff}.
In terms of $G_{{\rm eff}}$, the dark-energy component acts as an
exact cosmological constant for any $f$. Under the definition~\eqref{eq:rhoDE},
which uses $G$, the equation of state equals $-1$ only if $f_{Q}(Q_{0})=1$.
For example, $f(Q)=Q+\alpha(-Q)^{n}$ gives 
\begin{equation}
\Lambda_{{\rm eff}}=\frac{(n-1)\,\alpha\,(-Q_{0})^{n}}{2\left[1-n\alpha(-Q_{0})^{n-1}\right]}.
\end{equation}
Because $Q_{0}$ is an integration constant fixed by the connection,
the value of $\Lambda_{{\rm eff}}$ is accommodated by choosing $Q_{0}$
rather than predicted by the theory.

\subsection{Non-unique dark energy}

In the volume-changing frames, $\lambda(t)$ remains free and enters
$\rho_{{\rm DE}}$ both directly and through $Q$. For a given $f(Q)$
and matter content, different choices of $\lambda(t)$ therefore yield
different $w_{{\rm DE}}(z)$, and two cosmological histories can agree
up to the present epoch before diverging in the future. Thus $f(Q)$
alone does not uniquely fix its dark-energy phenomenology, and an
additional physical principle is required to fix the connection.

For pressureless matter, the difference of Eqs.~\eqref{eq:rho}--\eqref{eq:p}
does not contain $\lambda$, because $A-B=H$ for all moving frames,
and gives an equation for $Q$ alone, 
\begin{equation}
2Hf_{QQ}\,\dot{Q}=\rho_{m}-\left(6H^{2}+2\dot{H}-Q\right)f_{Q}-f.\label{eq:Qode}
\end{equation}
One can therefore prescribe an expansion history $H(t)$, solve Eq.~\eqref{eq:Qode}
for $Q(t)$, and obtain the corresponding $\lambda(t)$ from the Friedmann
equation \eqref{eq:rho}, 
\begin{equation}
\lambda=\frac{2}{f_{QQ}\,\dot{Q}}\left[\rho_{m}-3H^{2}f_{Q}+\tfrac{1}{2}\left(f_{Q}Q-f\right)\right].\label{eq:lambdaH}
\end{equation}
This construction holds as long as $f_{QQ}\dot{Q}$ does not vanish;
where it vanishes, $\lambda$ generically diverges and the frame becomes
singular. A nonlinear $f(Q)$ model can therefore reproduce any prescribed
expansion history including a $\Lambda$CDM like evolution or one
that crosses the phantom divide $w=-1$ without an explicit cosmological
constant. In these frames, the dark energy evolution is governed mainly
by the frame motion rather than by the functional form of $f(Q)$. 

\section{Conclusions}

\label{sec:conclusions}

In this paper, we have studied  the remnanat family of affine connections in $f(Q)$
cosmology that yield homogeneous and isotropic background equations
without requiring the connection to share the symmetries of the FLRW
metric. We have shown that the background equations impose only two
conditions: the non-metricity scalar $Q$ must depend solely on time,
and the time component of the non-metricity conjugate $P^{t}{}_{\mu\nu}$
must take the FLRW form. The spatial components $P^{i}{}_{\mu\nu}$
remain unconstrained at this level and can break both homogeneity
and isotropy.

Restricting attention to connections generated by coordinate maps
that are affine in the spatial coordinates with time dependent coefficients,
we have classified, for $f_{QQ}\dot{Q}\neq0$, all such connections
that yield FLRW equations. Each corresponds to the coincident gauge
in a moving frame, and its background equations depend only on $\lambda=\operatorname{tr}M$
and $\nu=k\,\lambda-\operatorname{tr}M^{2}$. Frames with $\operatorname{tr}M=\operatorname{tr}M^{2}=0$
are indistinguishable from the coincident gauge at the background
level, so coincident-gauge dark energy remains unchanged for an entire
family of anisotropic and inhomogeneous connections. The remaining
volume preserving frames are allowed only when $Q$ is constant, reducing
every $f(Q)$ model to General Relativity with an effective cosmological
constant. In the case volume changing frames $f(Q)$ and the initial
data no longer fix the expansion history uniquely, and two solutions
can coincide up to some time and subsequently diverge. Without a cosmological
constant, a nonlinear $f(Q)$ can therefore reproduce a $\Lambda$CDM like
history, or one crossing $w=-1$, provided $f_{QQ}\dot{Q}$ does not
vanish.

The fourth case of Eq.~\eqref{eq:onshellgen}, $A=0$ with $\beta\neq0$,
is empty for moving frames; whether general flat connections realise
it remains an open question.

These connections are not merely different coordinate descriptions
of the same solution. A diffeomorphism mapping $(g,0)$ to $(g,\Gamma_{\xi})$
must preserve the FLRW metric. For a generic scale factor $a(t)$,
such a map is a constant spatial translation or rotation, which leaves
the vanishing connection invariant. Hence, whenever $\Gamma_{\xi}\neq0$,
the pairs $(g,\Gamma_{\xi})$ and $(g,0)$ represent inequivalent
solutions, and for the invisible frames they share the same background
metric. The background equations cannot distinguish them, because
the difference resides entirely in $P^{i}{}_{\mu\nu}$.

An important open question is how this structure affects cosmological
perturbations. The components $P^{i}{}_{\mu\nu}$ enter the linear
perturbation equations through $2f_{QQ}P^{i}{}_{\mu\nu}\,\partial_{i}\delta Q$,
so equivalence at the background level does not imply equivalence
at the perturbative level. This is particularly relevant to the strong coupling
and ghost problems reported around the symmetric branches \citep{gomes2024,heisenberg2024pert},
and motivates studying perturbations around different members of the
remnant family. More broadly, the analysis should be extended beyond
the affine class to include spatially curved FLRW geometries \citep{shabani2024,jensko2025}
and other spacetimes, such as static spherical symmetry \citep{lin2021,bahamonde2022}.

\section*{Conflict of interest}

The author declares no conflict of interest.

\section*{Funding}

The author did not receive support from any organisation for the submitted
work.

\section*{Data availability statement}

This work is purely analytical. No new data were created or analysed
in this study. The derivations are given in the text and in Appendices~\ref{app:frames-1}--\ref{app:connection-equation}.

\appendix
\global\long\def\thesection{\Alph{section}}%

\section{The linear class: reduction}

\label{app:frames-1}

In this appendix, we show how the linear class reduces to the moving
frames, up to constant linear maps. We write $\xi^{\mu}\rightarrow(\xi^{t},\xi^{i})$,
with 
\begin{equation}
\xi^{t}=T(t)+\Omega_{i}(t)\,x^{i},\qquad\xi^{i}=S^{i}{}_{j}(t)\,x^{j}+v^{i}(t).\label{eq:app-linear}
\end{equation}
Since $\det(\partial\xi^{\mu}/\partial x^{\nu})\neq0$, the spatial
Jacobian $\partial_{j}\xi^{\mu}$ has rank three. If $\det S=0$ at
some time, a constant linear map $\xi\to\Lambda\xi$, which does not
change $\Gamma$, gives $\det S\neq0$ near that time, and we assume
this from now on.

Since $\partial_{j}\partial_{k}\xi^{\mu}=0$, we find $Q_{itt}=-2g_{tt}\Gamma^{t}{}_{ti}$,
$Q_{ijk}=0$ and $Q_{i}=-2\Gamma^{t}{}_{ti}$, and a short calculation
gives 
\begin{equation}
P^{t}{}_{ti}=-\tfrac{1}{2}L^{t}{}_{ti}
\tfrac{1}{8}Q_{i}=
\tfrac{1}{2}\Gamma^{t}{}_{ti}+\tfrac{1}{4}\Gamma^{t}{}_{ti}=
\tfrac{1}{4}\,\Gamma^{t}{}_{ti}.
\end{equation}
To evaluate $\Gamma^{t}{}_{ti}$, we need the inverse Jacobian, which
reads 
\[
\mathbf{J}^{-1}=\frac{\partial x}{\partial\xi}=\frac{1}{D}\begin{pmatrix}1 & -\,\Omega S^{-1}\\[2pt]
-\,S^{-1}(\dot{S}x+\dot{v}) & D\,S^{-1}+S^{-1}(\dot{S}x+\dot{v})\,\Omega S^{-1}
\end{pmatrix},
\]
with $D=\dot{T}+\dot{\Omega}x-\Omega S^{-1}(\dot{S}x+\dot{v})\neq0$.
We obtain the connection component 
\begin{equation}
\Gamma^{t}{}_{tj}=\frac{1}{D}\big(\dot{\Omega}-\Omega S^{-1}\dot{S}\big)_{j}=\frac{1}{D}\Big[\frac{d}{dt}\big(\Omega S^{-1}\big)S\Big]_{j}.
\end{equation}

Hence, the condition $P^{t}{}_{ti}=0$ implies $\Omega_{i}=c_{j}S^{j}{}_{i}$,
where $c_{j}$ is a constant vector. Applying the constant map $\xi^{t}\to\xi^{t}-c_{j}\xi^{j}$
gives $\xi^{t}=T-c_{j}v^{j}$, which no longer depends on $x$. The
class thus reduces to the moving frames $\xi^{t}=T(t)$, $\xi^{i}=S^{i}{}_{j}(t)\,x^{j}+v^{i}(t)$. 

\section{Non-metricity of the moving frames}

\label{app:frames}

Here we compute $Q$, $A$ and $B$ for $\xi=(T(t),\,S(t)x+v(t))$,
with $M\equiv S^{-1}\dot{S}$, $\lambda\equiv\operatorname{tr}M$
and $k\equiv\ddot{T}/\dot{T}$.

From the identity~\citep{heisenberg2024review}, we write 
\begin{equation}
Q=\mathring{R}+\mathring{\nabla}_{\alpha}\left(Q^{\alpha}-\tilde{Q}^{\alpha}\right).\label{eq:Qintrave}
\end{equation}

We start with the connection $\Gamma^{\lambda}{}_{\mu\nu}=(\mathbf{J}^{-1})^{\lambda}{}_{\rho}\,\partial_{\mu}\partial_{\nu}\xi^{\rho}$,
whose non-zero components are 
\begin{equation}
\Gamma^{t}{}_{tt}=k,\qquad\Gamma^{i}{}_{tj}=\Gamma^{i}{}_{jt}=M^{i}{}_{j},\qquad\Gamma^{i}{}_{tt}=\big[S^{-1}(\ddot{S}x+\ddot{v})-k\,S^{-1}(\dot{S}x+\dot{v})\big]^{i}.
\end{equation}
The quantity $\Gamma^{i}{}_{tt}$ grows linearly with $x$, and using
the relation $S^{-1}\ddot{S}=\dot{M}+M^{2}$, 
\begin{equation}
\partial_{i}\Gamma^{i}{}_{tt}=\dot{\lambda}+\operatorname{tr}M^{2}-k\lambda.\label{eq:divG}
\end{equation}
For a torsion-free connection, $L^{\alpha}{}_{\mu\nu}=\Gamma^{\alpha}{}_{\mu\nu}-\mathring{\Gamma}^{\alpha}{}_{\mu\nu}$.
Since the only non-zero Levi-Civita components of flat FLRW are $\mathring{\Gamma}^{t}{}_{ij}=a^{2}H\delta_{ij}$
and $\mathring{\Gamma}^{i}{}_{tj}=H\delta^{i}{}_{j}$, a direct subtraction
gives 
\begin{equation}
\begin{gathered}L^{t}{}_{tt}=k,\qquad L^{t}{}_{ij}=-a^{2}H\delta_{ij},\qquad L^{t}{}_{ti}=0,\\
L^{i}{}_{tj}=M^{i}{}_{j}-H\delta^{i}{}_{j},\qquad L^{i}{}_{tt}=\Gamma^{i}{}_{tt},\qquad L^{i}{}_{jk}=0.
\end{gathered}
\end{equation}
From $Q_{\alpha}=g^{\mu\nu}\nabla_{\alpha}g_{\mu\nu}=2\partial_{\alpha}\ln\sqrt{-g}-2\Gamma^{\mu}{}_{\alpha\mu}$
with $\sqrt{-g}=a^{3}$, we obtain 
\begin{equation}
Q_{t}=6H-2k-2\lambda,\qquad Q_{i}=0.
\end{equation}
The vector $V^{\alpha}\equiv Q^{\alpha}-\tilde{Q}^{\alpha}$ then
follows from $V^{\alpha}=g^{\mu\nu}L^{\alpha}{}_{\mu\nu}-g^{\alpha\beta}L^{\mu}{}_{\beta\mu}$,
which gives 
\begin{equation}
V^{t}=\lambda-6H,\qquad V^{i}=-\Gamma^{i}{}_{tt}.
\end{equation}
With $\mathring{R}=6(\dot{H}+2H^{2})$ and $\mathring{\nabla}_{\alpha}V^{\alpha}=a^{-3}\partial_{t}(a^{3}V^{t})+\partial_{i}V^{i}$,
Eqs.~\eqref{eq:divG} and \eqref{eq:Qintrave} yield 
\begin{equation}
\begin{aligned}Q & =6\dot{H}+12H^{2}+\dot{\lambda}+3H\lambda-6\dot{H}-18H^{2}-\big(\dot{\lambda}+\operatorname{tr}M^{2}-k\lambda\big)\\
 & =-6H^{2}+3H\lambda+\nu,\qquad(\nu\equiv k\lambda-\operatorname{tr}M^{2}).
\end{aligned}
\end{equation}
The $\dot{H}$ and $\dot{\lambda}$ terms cancel, and $Q$ is homogeneous.

Finally, the conjugate is $P^{t}{}_{\mu\nu}=-\tfrac{1}{2}L^{t}{}_{\mu\nu}+\tfrac{1}{4}V^{t}g_{\mu\nu}-\tfrac{1}{4}\delta_{(\mu}^{t}Q_{\nu)}$.
Inserting the results above into this expression, we obtain 
\begin{equation}
\begin{aligned}P^{t}{}_{tt} & =-\tfrac{1}{2}k-\tfrac{1}{4}(\lambda-6H)-\tfrac{1}{4}(6H-2k-2\lambda)=\tfrac{1}{4}\lambda,\qquad P^{t}{}_{ti}=0,\\
P^{t}{}_{ij} & =\left[\tfrac{1}{2}H+\tfrac{1}{4}(\lambda-6H)\right]a^{2}\delta_{ij}=\left(\tfrac{1}{4}\lambda-H\right)a^{2}\delta_{ij},
\end{aligned}
\end{equation}
so that $A=\tfrac{1}{4}\lambda$ and $B=\tfrac{1}{4}\lambda-H$, as
given in Eq. \eqref{eq:frameQAB}.

The spatial components follow from the same expression with the upper
index $i$, using $V^{i}=-\Gamma^{i}{}_{tt}$ and $Q_{i}=0$: 
\begin{equation}
\begin{aligned}P^{i}{}_{tt} & =-\tfrac{1}{2}\Gamma^{i}{}_{tt}+\tfrac{1}{4}\Gamma^{i}{}_{tt}=-\tfrac{1}{4}\Gamma^{i}{}_{tt},\qquad P^{i}{}_{jk}=-\tfrac{1}{4}a^{2}\,\Gamma^{i}{}_{tt}\,\delta_{jk},\\
P^{i}{}_{tj} & =-\tfrac{1}{2}\big(M^{i}{}_{j}-H\delta^{i}{}_{j}\big)-\tfrac{1}{8}\,\delta^{i}{}_{j}\,Q_{t}=-\tfrac{1}{2}M^{i}{}_{j}+\tfrac{1}{4}\left(k+\lambda-H\right)\delta^{i}{}_{j},
\end{aligned}
\end{equation}

\section{\texorpdfstring{The connection equation and Eq. (\ref{eq:onshellgen})}{The
connection equation and the on-shell condition}}

\label{app:connection-equation}

In this appendix, we show that, for an FLRW-form background, the conservation
of the effective fluid \eqref{eq:rho} and \eqref{eq:p}, which is
equivalent to the connection equation (Section~\ref{sec:condition}),
takes the form of Eq.~\eqref{eq:onshellgen}.

Let 
\begin{equation}
F\equiv f_{Q},\qquad J\equiv f_{QQ}\dot{Q}=\dot{F}.
\end{equation}
From Eqs.~\eqref{eq:rho} and~\eqref{eq:p}, we have 
\begin{equation}
\rho=3H^{2}F-\frac{1}{2}(FQ-f)+2JA,
\end{equation}
\begin{equation}
p=-(2\dot{H}+3H^{2})F+\frac{1}{2}(FQ-f)+2JB.
\end{equation}
Hence, 
\begin{equation}
\rho+p=-2\dot{H}F+2J(A+B),
\end{equation}
so that 
\begin{equation}
3H(\rho+p)=-6H\dot{H}F+6HJ(A+B).\label{eq:3Hrhop}
\end{equation}
Differentiating $\rho$, we obtain 
\begin{equation}
\dot{\rho}=6H\dot{H}F+3H^{2}J-\frac{1}{2}JQ+2\dot{J}A+2J\dot{A},\label{eq:rhodot}
\end{equation}
where we used $\dot{F}=J$ and 
\begin{equation}
\frac{d}{dt}(FQ-f)=\dot{F}Q=JQ.
\end{equation}
The connection equation is equivalent to 
\begin{equation}
\dot{\rho}+3H(\rho+p)=0.\label{eq:conservation}
\end{equation}
By substituting~\eqref{eq:3Hrhop} and~\eqref{eq:rhodot} into~\eqref{eq:conservation},
the terms $6H\dot{H}F$ cancel, giving 
\begin{equation}
2\dot{J}A+2J\dot{A}=J\left(\frac{1}{2}Q-3H^{2}-6H(A+B)\right).\label{eq:intermediate}
\end{equation}
On the other hand, 
\begin{equation}
2\frac{d}{dt}\left(a^{3}JA\right)=a^{3}\left[2\dot{J}A+2J\dot{A}+6HJA\right].
\end{equation}
Using~\eqref{eq:intermediate}, we then find 
\begin{equation}
\begin{aligned}2\frac{d}{dt}\left(a^{3}JA\right) & =a^{3}\left[J\left(\frac{1}{2}Q-3H^{2}-6H(A+B)\right)+6HJA\right]\\
 & =a^{3}J\left(\frac{1}{2}Q-3H^{2}-6HB\right).
\end{aligned}
\end{equation}
Finally, with 
\begin{equation}
\Delta Q\equiv Q+6H^{2},\qquad\beta\equiv B+H,
\end{equation}
we have 
\begin{equation}
\frac{1}{2}Q-3H^{2}-6HB=\frac{1}{2}\Delta Q-6H\beta.
\end{equation}
Therefore, 
\begin{equation}
2\frac{d}{dt}\left(a^{3}JA\right)=a^{3}J\left(\frac{1}{2}\Delta Q-6H\beta\right),\label{eq:app-connection-ODE}
\end{equation}
which is Eq.~\eqref{eq:onshellgen}.

 \bibliographystyle{unsrtnat}
\bibliography{references}

\end{document}